\PassOptionsToPackage{svgnames,table}{xcolor}
\PassOptionsToPackage{pagebackref,bookmarks}{hyperref}
\documentclass[journal]{vgtc}
\ifpdf
  \pdfoutput=1\relax
  \usepackage{graphicx}
  \DeclareGraphicsExtensions{.pdf,.png,.jpg,.jpeg}
\else
  \usepackage{graphicx}
  \DeclareGraphicsExtensions{.eps}
\fi
\graphicspath{{figures/}{pictures/}{images/}{./}}

\usepackage{microtype}
\usepackage{orcidlink}
\usepackage{textcomp}
\usepackage{mathptmx}
\usepackage{times}

\usepackage{cite}

\usepackage{tabu}
\usepackage{booktabs}
\usepackage{subcaption}
\usepackage{amsmath}
\usepackage{amsfonts}
\usepackage{multirow}
\usepackage{makecell}
\usepackage{cases}

\usepackage{xcolor}
\usepackage{colortbl}
\definecolor{light-gray}{gray}{0.6}
\definecolor{lavender}{rgb}{0.5,0.5,1.0}
\definecolor{background}{HTML}{1f77b4}
\definecolor{piggypink}{HTML}{fddde6}
\definecolor{orangepeel}{HTML}{ff9f00}
\definecolor{purpleheart}{HTML}{69359c}
\definecolor{radicalred}{HTML}{ff355e}
\definecolor{green}{HTML}{4cbb17}
\definecolor{sunsetorange}{HTML}{fd5e53}
\definecolor{latentyellow}{HTML}{F2B66E}
\definecolor{repred}{HTML}{FF7F7F}
\definecolor{learnableblue}{HTML}{A6CAEC}

\def\_{\rule{.3em}{.15ex}}

\newcommand{\hot}[1]{{\color{black}#1}}
\newcommand{\rev}[1]{{\color{black}#1}}

\newenvironment{myitemize}{%
  \begin{itemize}
  \setlength{\itemsep}{1pt}
  \setlength{\parskip}{0pt}
  \setlength{\parsep}{0pt}
}{\end{itemize}}

\usepackage{lipsum}
\usepackage{tikz}
\definecolor{SomeColor}{RGB}{0,150,255}

\onlineid{4998}
\vgtccategory{Research}
\vgtcpapertype{Technique}

\title{Context-Aware Semantic Exploration of Flow Fields\\via Regional Structure Representation}
\author{Weihan Zhang~\orcidlink{0009-0008-3420-6919}, Zehua Yu~\orcidlink{0009-0000-7695-6939}, and Jun Tao~\orcidlink{0000-0003-4247-3490}, \textit{Member, IEEE}}

\authorfooter{
\item Weihan Zhang is with the School of Computer Science and Engineering, Sun Yat-sen University, Guangzhou, China. E-mail: zhangwh79@mail2.sysu.edu.cn.
\item Zehua Yu is with Shenzhen Jingtai Technology Co., Ltd. (Xtalpi), Shenzhen, China. E-mail: zehua.yu@xtalpi.com.
\item Jun Tao is with the School of Computer Science and Engineering, Sun Yat-sen University, Guangzhou, Guangdong, China, and the National Supercomputer Center in Guangzhou, Sun Yat-sen University, Guangzhou, Guangdong, China. E-mail: taoj23@mail.sysu.edu.cn. He is the corresponding author.
}

\abstract{
Flow visualization supports the analysis and exploration of complex flow structures through the investigation of flow patterns. Traditional interactive interfaces often require specialized visual representations and interactions, which may limit the accessibility of flow exploration. Natural language-based interfaces provide an alternative way to express semantic exploration goals. However, existing language-driven approaches primarily represent flow patterns using individual streamlines, limiting their ability to capture regional structures jointly formed by neighboring streamlines.
In this paper, we propose a framework for regional and context-aware semantic representation of flow structures. To capture interactions among multiple streamlines, we construct flow patches as regional primitives that aggregate neighboring streamlines along binormal directions into coherent local structures. We embed these patches into a latent space aligned with language models to enable semantic correspondence between flow structures and textual descriptions. We further leverage attention mechanisms to identify relevant contextual patches, enabling context-dependent interpretation of flow structures.
To support interactive exploration, we integrate our framework into an interface that supports natural language-based querying and visualization of flow structures. Through case studies and evaluations, we demonstrate that our approach supports semantic exploration and facilitates the discovery of flow patterns.
}

\begin{document}
\firstsection{Introduction}
\maketitle

Flow visualization has long been a fundamental tool for analyzing and exploring flow patterns in the scientific visualization community. By transforming complex flow data into visual representations, it enables users to investigate underlying flow structures and gain insights tailored to specific analytical tasks.
\rev{Existing approaches support flow exploration through streamline-based visualization~\cite{jobard1997creating,xu2010information} and feature extraction methods~\cite{peikert2009cp1,ye2005cp2,sadle2004vortex,gunther2025vortexcore}.
While individual streamline representations primarily characterize local trajectory geometry, regional flow patterns may involve coordinated behaviors and spatial relationships among neighboring streamlines~\cite{zafar2024hairpin,nguyen2020taylorcouette,nsonga2020splat,nsonga2019detection}.
Feature extraction methods identify flow structures based on predefined criteria, which may limit their flexibility in open-ended exploration.
To support more flexible exploration, semantic interaction techniques allow users to specify flow patterns through predefined descriptors~\cite{tao2017semantic,salzbrunn2006predicates,liu2021IGScript}.
More recently, natural language interfaces have enabled users to express exploration goals through textual queries~\cite{voigt2022survey,shen2023towards}, with applications in scientific visualization~\cite{ai2026nli4volvis,tang2025texgs,zhao2026natural,huang2022flownl,zhang2026semantic,li2025flowllm}.}

Despite these advances, \hot{existing approaches~\cite{huang2022flownl,zhang2026semantic}} remain limited in supporting the language-driven exploration of regional streamline patterns. Methods based on predefined features or semantic descriptors depend on pattern-specific definitions, while recent language-driven approaches primarily represent individual streamlines or segments. 
% Although such representations capture local streamline geometry, they provide limited support for regional patterns jointly exhibited by neighboring streamlines. 
\hot{Although such representations capture local streamline geometry, they do not explicitly account for the spatial organization of neighboring streamlines, such as their relative convergence or spreading. Consequently, geometrically similar streamline segments may belong to different regional flow configurations, making these patterns difficult to distinguish through individual streamline representations alone.}
% Moreover, some higher-level patterns can only be distinguished by considering the spatial relationships among multiple local regions.
\hot{Moreover, some higher-level flow patterns emerge from the spatial arrangement of multiple neighboring regions, where their combined geometric behaviors cannot be fully characterized by individual structures alone, as illustrated in~\cref{fig:motiv}.}
A representation that captures both regional streamline configurations and their surrounding context is therefore needed to establish meaningful correspondences with natural language queries.

To address the challenges above in the semantic exploration of steady flow fields, we propose a framework for regional and context-aware semantic representation of flow structures.
% Since many regional flow patterns are characterized by the coordinated spatial organization of neighboring streamlines rather than the geometry of individual streamline segments, we construct flow patches as regional primitives by grouping neighboring streamlines into coherent local structures, thereby enabling the representation of regional flow structures beyond individual streamline segments.
\rev{Many regional flow patterns are characterized by the coordinated spatial organization of neighboring streamlines rather than individual streamline geometry. To capture these patterns, we group neighboring streamlines into coherent local structures and construct flow patches as regional primitives. This enables the representation of regional flow structures beyond individual streamline segments.}
Building upon these regional representations, we establish semantic alignment between flow structures and textual descriptions through two complementary tasks, \textit{flow-to-text generation} and \textit{text-to-flow retrieval}, enabling natural language-based exploration of regional flow structures.

To construct flow patch representations, we first sample streamlines along binormal curves, which provide a coherent organization of neighboring streamlines for capturing regional flow behaviors. Neighboring streamlines are then grouped to form flow patches, which serve as regional primitives for representing coherent flow structures. Each flow patch is encoded into a compact latent representation that captures both the geometry of individual streamlines and the structural relationships among neighboring streamlines, based on an extension of the streamline flow encoder~\cite{zhang2026semantic}. The resulting representation is invariant to rigid transformations, allowing geometrically similar flow patterns to be represented consistently regardless of their spatial locations.

Building on the previous semantic alignment framework for individual streamline segments~\cite{zhang2026semantic}, we extend language-driven exploration to regional flow structures characterized by multiple neighboring streamlines. For \textit{flow-to-text generation}, we also use a lightweight projector to map regional flow representations into the token embedding space of a language model. This allows the language model to generate descriptions conditioned on both individual streamline geometry and the relationships among streamlines within a patch. For \textit{text-to-flow retrieval}, however, independently aligning each patch with a textual query is insufficient because the semantic meaning of a regional structure may depend on its neighboring patches. We therefore formulate retrieval as a context-aware matching task, in which textual queries are compared with patch representations that incorporate both local structure and inter-patch relationships.

To implement context-aware retrieval, we first refine each flow patch representation by incorporating information from neighboring patches. A self-attention mechanism models the interactions among neighboring patches, allowing each patch to incorporate its local structural context. Based on the resulting context-aware representations, we use a cross-attention mechanism to model the correspondence between textual queries and flow patches. In this process, the textual embedding serves as the query and attends to the flow patches that are most relevant to the given description. This design enables the retrieval of regional flow structures from semantic descriptions while accounting for the structural relationships among neighboring patches.

In summary, our contributions can be described as follows:

\begin{myitemize}

\item We propose a \emph{representation learning approach for flow patches} that models coherent regional structures formed by multiple neighboring streamlines, extending flow representation beyond individual streamline segments.

\item We develop a \emph{context-aware representation mechanism} that models interactions among neighboring flow patches, enabling the semantic representation of each patch to adapt to its local structural context.

\item We integrate these regional and context-aware representations into a semantic alignment framework, supporting natural language-based exploration of complex regional flow structures.

\end{myitemize}
\section{Related Work}

In this section, we review existing approaches for extracting and understanding flow patterns in flow visualization. We then discuss prior work on natural language-driven visualization, followed by recent advances in multi-modal alignment.

\textbf{Extraction of flow patterns.}
\rev{Flow pattern extraction has been extensively studied in scientific visualization~\cite{post2003state,pobitzer2011state,heine2016survey}.
Attribute-based methods identify flow features using derived physical quantities~\cite{hunt1988eddies,jeong1995identification}, while topology-based approaches characterize flow structures through topological analysis~\cite{schneider2008interactive,bremer2015identifying}.
Shape-based methods further enable geometric characterization and similarity-based matching of streamline patterns.
For instance, Lu~et~al.~\cite{lu2013exploring} introduced curvature histogram descriptors, while Li~et~al.~\cite{li2014streamline} developed bag-of-features signatures for streamline similarity analysis.
Wang~et~al.~\cite{wang2017stream} extended pattern search to multiple streamlines through segment alignment.
Other approaches explored streamline similarity using Hausdorff distance~\cite{rossl2012embedding} or Procrustes distance~\cite{tao2015vocabulary} to support geometric pattern matching.
More recently, learning-based techniques have also been investigated for flow feature extraction and analysis~\cite{berenjkoub2020vortex,kim2019robust}.
}

\hot{These techniques support pattern matching through geometric descriptors~\cite{lu2013exploring} and similarity measures~\cite{tao2015vocabulary,li2014streamline} defined on individual streamlines. Although combinations of streamline segments have also been studied~\cite{wang2017stream}, this approach still builds upon individual segments rather than explicitly representing regional patterns. In contrast, our approach learns regional representations that encode both the geometric relationships among streamlines within a patch and the spatial context among neighboring patches, providing a foundation for language-driven exploration without requiring predefined geometric query examples.}

\hot{\textbf{Regional flow pattern analysis and representation.}}
\rev{Several studies have investigated the extraction and analysis of regional flow structures. Nguyen~et~al.~\cite{nguyen2020taylorcouette,nguyen2021dynamic} analyzed multiscale coherent structures in turbulent flows. Nsonga~et~al.~\cite{nsonga2019detection,nsonga2020splat} developed methods for detecting and visualizing splat and anti-splat events, while Zafar~et~al.~\cite{zafar2024hairpin} extracted and characterized hairpin vortices using geometric and physical attributes.}
\hot{Beyond feature-specific analysis, regional representations have been explored to characterize the spatial organization of multiple flow elements. Yu~et~al.~\cite{yu2012hierarchical} grouped neighboring streamlines into hierarchical bundles for multiscale visualization.}
\rev{Han~et~al.~\cite{han2018flownet} introduced FlowNet to learn spatial patterns of streamlines and stream surfaces through volumetric representations.}
\hot{Su~et~al.~\cite{su2023importance} employed binormal seeding curves to generate stream surfaces guided by importance fields. An and Wang~\cite{an2025surfpatch} proposed SurfPatch for matching and exploring stream surface patches. Tao~et~al.~\cite{tao2017semantic} modeled relationships among flow objects using a semantic flow graph.}

\hot{Existing studies provide effective approaches to flow pattern extraction and analysis based on physical, topological, or geometric criteria, but typically target specific patterns or application domains. In contrast, our approach learns regional geometric representations that preserve richer flow information, as demonstrated by their ability to reconstruct the original flow patterns. These learned representations also provide a flexible foundation for integration with other learning-based techniques, such as cross-modal semantic alignment.}

\textbf{Natural language for visualization.}
\rev{Natural language interfaces (NLIs) have been widely studied to support visualization creation, exploration, and interaction through textual queries~\cite{shen2023towards,voigt2022survey,yu2020flowsense}. Recent advances in large language models (LLMs) have further enabled automated visualization generation and interactive manipulation~\cite{wu2024Automated,jeong2024text,jia2024voice}. In scientific visualization, VizGenie~\cite{biswas2026vizgenie} integrates domain-specific tools with LLM-driven capability expansion to support scientific data exploration. FlowNL~\cite{huang2022flownl} translates natural language queries into declarative expressions, while FlowLLM~\cite{li2025flowllm} enables conversational exploration of flow data. Zhang~et~al.~\cite{zhang2026semantic} introduced automatic semantic alignment between streamline representations and natural language for flow pattern exploration. Other recent approaches have explored language-guided viewpoint navigation~\cite{zhao2026natural} and semantic interaction and editing of scientific visualizations~\cite{ai2026nli4volvis,tang2025texgs}.}

\hot{FlowNL~\cite{huang2022flownl}, VizGenie~\cite{biswas2026vizgenie}, and FlowLLM~\cite{li2025flowllm} focus on grammar- or LLM-driven interaction with visualization systems, relying on other representation techniques to identify flow patterns. In contrast, our approach learns flow pattern representations and aligns them with natural language. Compared with Zhang~et~al.~\cite{zhang2026semantic}, which focuses on individual streamlines or segments, our approach captures regional patterns by modeling relationships among multiple streamlines and neighboring patches.}

\textbf{Multi-modal alignment.}
% Recent advances in multimodal alignment in the learning community can be broadly categorized into two main paradigms.
Recent advances in multimodal alignment can be broadly organized into two paradigms. 
% The first paradigm relies on cross-attention mechanisms to fuse different modalities.
% The first relies on cross-attention mechanisms to fuse heterogeneous modalities.
% Representative works such as Flamingo~\cite{alayrac2022flamingo} and BLIP-2~\cite{li2023blip2} introduce cross-attention modules to bridge visual features with language models, enabling effective multimodal interaction and alignment.
Representative models such as Flamingo~\cite{alayrac2022flamingo} and BLIP-2~\cite{li2023blip2} introduce cross-attention modules between visual encoders and language models, enabling effective information exchange and fine-grained vision-language alignment.
% The second paradigm adopts simpler projection-based strategies that directly map non-textual features into the semantic space of language models~\cite{liu2024llava,xu2024pointllm,wang2024graphllm}. 
The second adopts projection-based strategies that map non-textual features directly into the semantic space of language models~\cite{liu2024llava,xu2024pointllm,wang2024graphllm}.
For instance, LLaVA~\cite{liu2024llava} employs a lightweight MLP projector to align visual embeddings with the token embedding space of a large language model, demonstrating that effective alignment can be achieved through direct feature projection without complex fusion mechanisms.

The visualization community has also made substantial contributions to understanding multi-modal alignment through interpretable analysis of embedding spaces. 
Yu et al.~\cite{yu2026parallel} proposed a multi-scale visual analytics framework that aligns and compares embedding structures across modalities via coordinated hierarchical cluster views. 
% To facilitate interpretable analysis of cross-modal correspondences and discrepancies, DKMap~\cite{ye2026dkmap} introduces alignment-aware dimensionality reduction for multi-scale exploration of vision-language embeddings, while SPEC~\cite{jalali2025towards} enables explainable comparison by revealing structural correspondences and inconsistencies across representation spaces.
% Recent studies have also examined how MLLMs interpret and reason about visualizations.
Miller et al.~\cite{miller2026mllm} investigated MLLMs' perception of network visualization principles and showed that their judgments can approach human-expert performance, although their explanations often rely on visual proxies rather than explicit computation.
For chart-oriented understanding, Charts-of-Thought~\cite{das2026chartsthought} improves LLM visualization literacy by decomposing chart question answering into structured data extraction, verification, and analysis.
Complementary efforts such as MLLM4ChartQA~\cite{zeng2024mllm4chartQA} and ChartGPT~\cite{tian2024chartgpt} focus on adapting multimodal models to chart question answering, visual reasoning, and chart generation.

\section{Motivation}

\hot{Flow visualization provides visual representations of flow structures, allowing users to examine their spatial organization and interpret characteristic flow patterns. A key challenge is determining an appropriate representation scope to capture the geometric relationships underlying these patterns.}
Existing flow pattern representation approaches~\cite{huang2022flownl,zhang2026semantic} often rely on representations at the level of individual streamlines or local streamline segments. This allows certain flow patterns (e.g., vortex structures) to be captured, but it may fail to capture patterns involving interactions among multiple streamlines (e.g., diverging or twisting flow).

To capture flow patterns beyond individual streamlines, it is necessary to consider groups of streamlines that form coherent local structures. However, exhaustively searching over all possible streamline groupings is computationally prohibitive, making it necessary to impose structure when forming such groups. A common strategy is to sample streamlines along specific trajectories that guide their organization. For example, prior work has shown that binormal curves provide a meaningful way to connect neighboring streamlines~\cite{tao2017sketch}, as these directions are well aligned with the underlying flow and help form locally consistent regions. Such approaches effectively elevate individual streamline segments to surface-like patches.
\hot{This structured organization provides a practical way to capture the relative geometry of neighboring streamlines while avoiding arbitrary combinations of unrelated trajectories.}
However, existing methods~\cite{an2025surfpatch} typically rely on handcrafted features and predefined distance measures to distinguish complex flow patterns from these patches. As a result, they lack a learned representation that can be readily integrated with other modules, such as semantic alignment.

\begin{figure}
    \centering
    \includegraphics[width=1\linewidth]{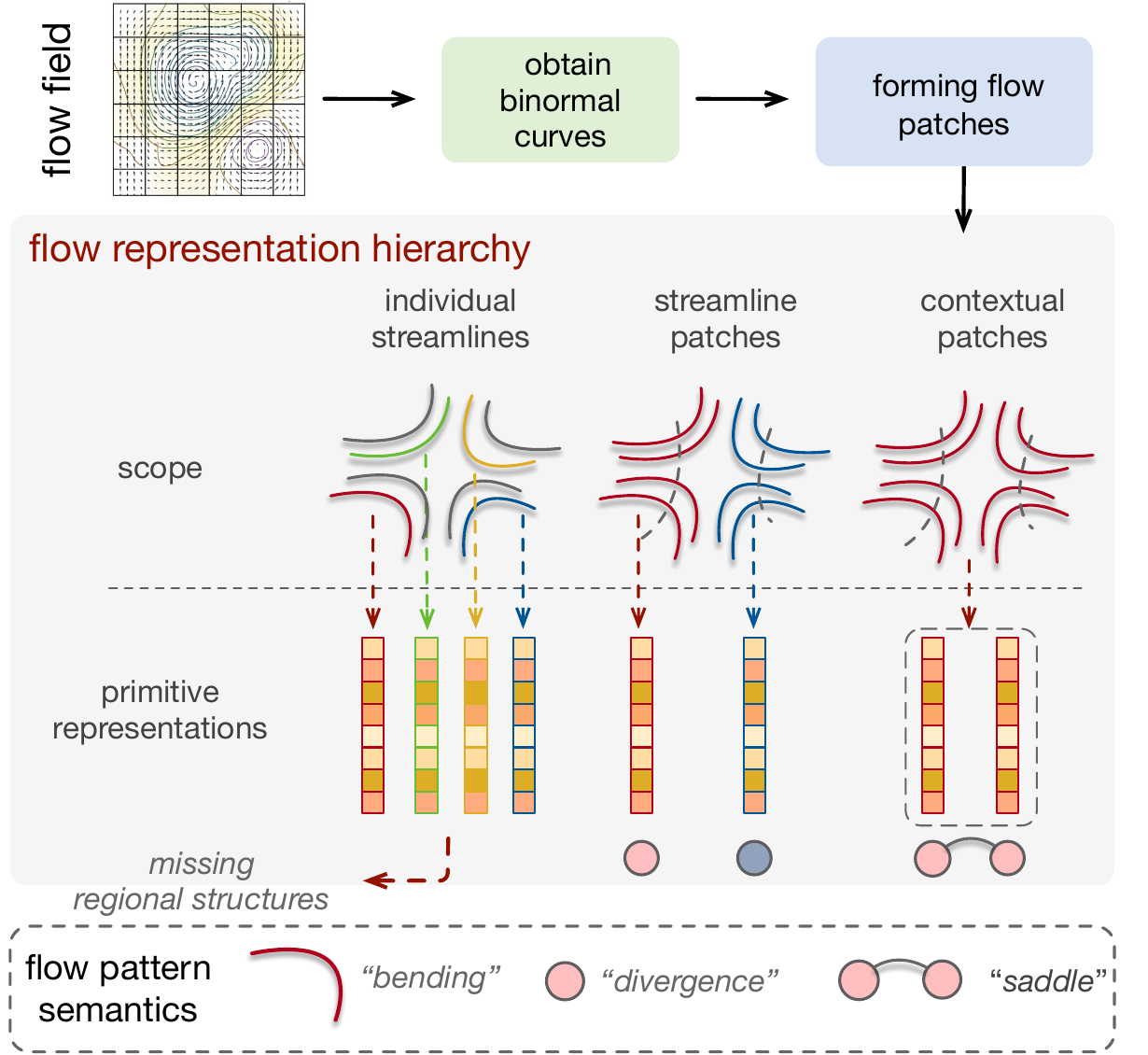}
    \caption{Overview of flow representation hierarchy and motivations. Different representation scopes capture different levels of flow semantics. Representations based on individual streamlines are inherently local and may miss flow structures. Extending the scope to groups of streamlines enables the representation of more structured regional behaviors. At a broader contextual level, complex flow patterns emerge from the relationships among multiple patches.}
    \label{fig:motiv}
\end{figure}

\rev{However, some complex flow patterns emerge at a larger spatial scope, where relationships among multiple regional structures become essential. Although individual patches capture coherent local flow behaviors, they may not fully characterize patterns formed by the combined configuration of neighboring regions.}
\hot{For example, patches with similar local geometry may participate in different regional configurations, leading to different structural interpretations depending on their surrounding context.}
\rev{Such patterns depend not only on the geometry within each patch but also on the spatial arrangement and relationships among adjacent patches. As illustrated in~\cref{fig:motiv}, this motivates the need for contextual representations that account for both local regional structures and their surrounding spatial relationships.}

\textbf{Example.}
\rev{\cref{fig:motiv} illustrates a saddle-like flow configuration to demonstrate how different representation scopes reveal different aspects of flow structures.}
At the \emph{individual streamline level}, each streamline is interpreted independently, where only local geometric features can be observed. In this example, each streamline appears as a bending curve, indicating a turning flow but providing limited insight into the overall structure.
At the \emph{patch level}, streamlines are grouped along the dashed binormal curves to form two patches (shown in red and blue). When each patch is considered independently, it reveals a coherent local pattern, such as a diverging flow. However, this level still captures only partial information about the underlying flow structure.
At the \emph{contextual level}, the interaction between these patches is taken into account. By considering their spatial arrangement and opposing directions, the two diverging regions together form a saddle-like pattern, as shown on the left of the figure.

\section{Our Framework}

\begin{figure*}[h]
    \centering
    \includegraphics[width=1\linewidth]{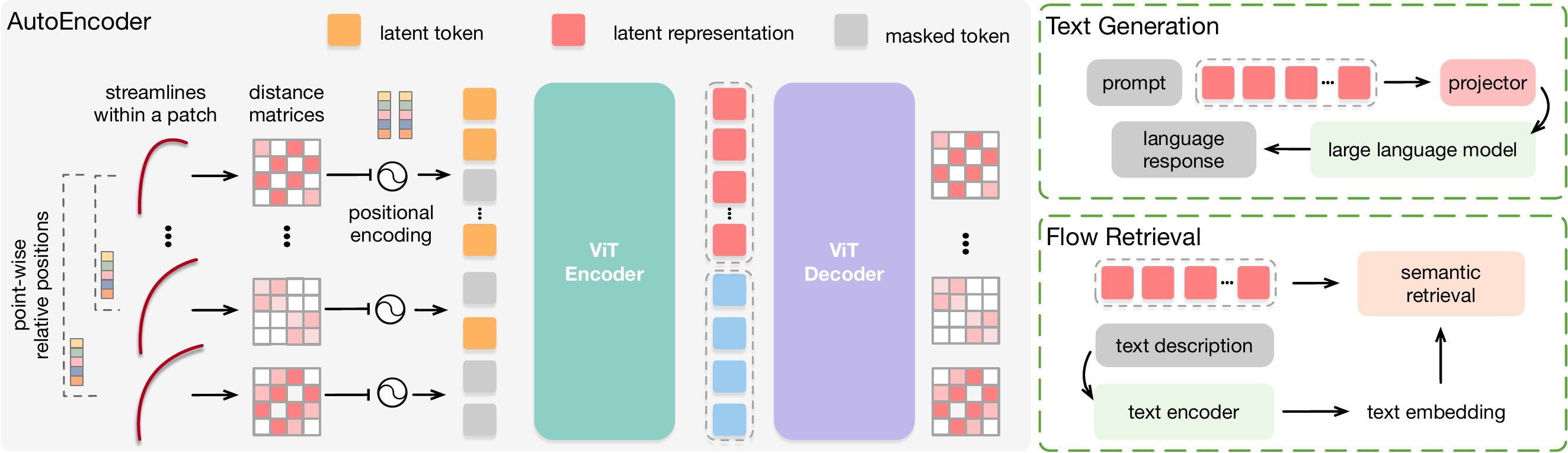}
    \caption{The illustration depicts our proposed framework. Flow patches constructed from the flow field are encoded into latent representations using an autoencoder based on a transformer architecture. These representations serve as a unified embedding of flow patterns and support two complementary tasks: \textit{text generation}, which produces semantic textual descriptions through an LLM, and \textit{semantic retrieval}, which matches relevant flow patterns conditioned on textual queries. }
    \label{fig:framework}
\end{figure*}

We propose a framework for regional and context-aware semantic modeling of flow structures, consisting of flow patch construction, patch representation, contextual modeling, and semantic alignment. We first construct flow patches by sampling and grouping streamlines into locally coherent regions. Each patch is encoded to capture both streamline shape and its relative spatial relationships, while ensuring invariance to rigid transformations. We then apply attention-based aggregation to model interactions among patches and produce contextual representations. Finally, we align flow representations with natural language, supporting both flow-to-text generation and text-to-flow retrieval, as shown in~\cref{fig:framework}.

\subsection{Regional Flow Patch Construction}

% \textbf{Representation rationale.}
% Representing complex flow behaviors requires a geometric representation that supports both structural characterization and visual exploration. We adopt streamlines for geometry-oriented semantic exploration of steady flow fields because they provide compact and directly inspectable trajectory representations. However, individual streamlines are insufficient for regional patterns formed by multiple neighboring trajectories. Stream surfaces provide continuous regional representations, while our flow patches retain the constituent streamlines as discrete elements, preserving both trajectory geometry and inter-streamline organization in fixed-granularity units suitable for representation learning and semantic retrieval.

\hot{
\textbf{Representation rationale.}
While individual streamlines describe local trajectory geometry, stream surfaces provide a continuous representation of regional flow structures. Inspired by this, we use streamline segments as basic elements and connect them into patch-like structures to capture more complex regional patterns. These patches preserve both trajectory geometry and inter-streamline spatial relationships, providing regional representations for subsequent contextual modeling and semantic retrieval. Note that unlike general geometric patches, these patches still encode the directional information of the underlying flow.}

\textbf{Regional flow sampling.}
To construct flow-aligned regional patches, we sample neighboring streamlines along the binormal direction. Together with the tangent and normal vectors, the binormal vector defines a local frame along a streamline. Spatial partitions, such as uniform flow blocks~\cite{chen2025flowhon}, organize samples according to their locations but may group trajectories with different upstream origins and subsequent behaviors. In contrast, sampling along the binormal direction examines neighboring trajectories across the primary flow direction, allowing the patch to capture cross-sectional variations in their spatial organization. This flow-aligned organization provides a consistent basis for constructing local patches that reflect variations among neighboring streamlines.
We first compute the binormal field from the input vector field and use the entropy distribution to initialize the tracing of binormal curves. These curves tend to pass through regions with pronounced flow variation and provide guiding structures for organizing streamline seeds. 
Along each binormal curve, we apply a two-stage sampling strategy. We first use cumulative-curvature sampling to allocate more samples to geometrically varying regions while avoiding redundant samples in relatively straight portions of the curve~\cite{tao2017sketch}. We then regularize the sampled positions to maintain a more uniform spatial distribution along the curve. 
Based on these sampled positions, we construct regional flow patches, as patch-level representations provide an abstraction for capturing local geometric structures beyond individual flow elements~\cite{an2025surfpatch}. Specifically, streamlines are traced from the sampled seeds and grouped sequentially in sets of 16, such that each patch contains neighboring streamlines initialized from a local segment of the same binormal curve. 
% The streamlines within each patch are further clipped to a common length according to the extent of the corresponding binormal-curve segment, ensuring that they describe a comparable local flow region.
\hot{After bidirectional integration, the streamlines within each patch are truncated to a fixed maximum number of recorded points to control their spatial extent. This provides a consistent upper bound on streamline length while allowing shorter streamlines when integration terminates early.}
The resulting flow patches serve as the regional primitives for subsequent representation learning and semantic analysis.

\subsection{Flow Patch Representation}

To enable further analysis of regional flow patterns, we encode the sampled streamline patches into compact feature representations. Each patch contains a set of collected streamlines that describe the local flow behavior within a region. Our goal is to obtain a compact representation that preserves the structural relationships among the streamlines and stays invariant under rotations and translations.

\textbf{Patch transformation.}
We first transform the streamlines within one patch into distance matrices following the approach in~\cite{zhang2026semantic}. Specifically, each streamline is uniformly resampled to a fixed number of control points, and pairwise distances between these points are computed to form a distance matrix. The distance matrices are normalized to focus on the geometric pattern. Therefore, the resulting distance matrices preserve the geometric patterns of streamline segments while remaining insensitive to rigid transformations. To further capture the relationships among multiple streamlines within a patch, we extend this representation from individual streamlines to the patch level. Specifically, we compute pointwise relative distances between streamlines by measuring distances between corresponding control points across different streamlines, as shown in~\cref{fig:framework}. % This representation encodes the spatial arrangement among streamlines, allowing the model to capture coherent regional flow structures beyond isolated streamline patterns.
\hot{These two distance representations play complementary roles in the patch encoder: intra-streamline distance matrices are projected into tokens to characterize individual streamline geometry, while inter-streamline distances provide relative positional information that is incorporated into these tokens. Together, they enable the encoder to capture both individual streamline shapes and their regional spatial organization.}

\textbf{Representation network architecture.}
Since no supervision is available, we adopt an autoencoder-based framework to learn the patch representations. Specifically, we employ a Vision Transformer (ViT) architecture~\cite{dosovitskiy2020vit} as both the encoder and decoder to process the distance matrices within each patch and learn their latent representations, as illustrated in~\cref{fig:framework}. To obtain compact patch representations, we further adopt a Masked Autoencoder (MAE)~\cite{he2022mae,chen2025maetok} framework that performs masked learning based on the ViT.
In the encoder, we first embed the distance matrices into tokens (\tikz\draw[thick, fill=latentyellow] (0,0) rectangle (0.18,0.18);) with dimension $D$. A convolution projection is applied to each distance matrix to map it into an embedding vector, producing a sequence of tokens. This tokenization process converts the distance matrices into a representation while preserving the structural characteristics of the underlying streamline shapes.

% For positional encoding, we do not adopt standard sequential positional embeddings. Instead, we directly utilize the relative geometric relationships computed in the previous step as positional encoding. Specifically, the point-wise relative distances among streamlines within a patch are used to encode their spatial arrangement.

% For positional encoding, we do not adopt standard sequential positional embeddings. Instead, we directly utilize the relative geometric relationships computed in the previous step as positional encoding. Specifically, the point-wise relative distances among streamlines within a patch are used to encode their spatial arrangement. These relational features are then incorporated into the latent tokens, enabling the encoder to preserve the underlying geometric structure.

\hot{For positional encoding, we use relative geometric relationships instead of standard sequential positional embeddings to capture the spatial organization of streamlines. Specifically, we construct a relative distance matrix $\mathbf{R}$ by measuring the distances between corresponding control points of a reference streamline and all other streamlines within the patch. The resulting matrix is projected through an MLP and added to the convolutionally embedded distance matrices:}

\begin{equation}
\hot{\mathbf{X} = \mathrm{ConvEmbed}(\mathbf{A}) + \mathrm{MLP}(\mathbf{R}),}
\end{equation}

\hot{where $\mathbf{A}$ denotes the intra-streamline distance matrices and $\mathbf{R}$ represents the inter-streamline relative distances. This integration preserves both individual streamline geometry and relative spatial relationships while maintaining invariance to rigid transformations.}
\hot{These relational features are then incorporated into the token embeddings, enabling the encoder to preserve the underlying geometric structure.}

% Within each patch, we obtain tokens $\mathbf{x} \in \mathbb{R}^{N \times D}$, where $N = 16$. During training, a subset of tokens is randomly masked, and the remaining visible tokens are fed into the encoder to produce the latent representations (\tikz\draw[thick, fill=repred] (0,0) rectangle (0.18,0.18);). For the masked tokens, we additionally define a set of $M$ learnable latent tokens $\mathbf{z} \in \mathbb{R}^{M \times D}$ to replace their positions.
% The encoder transformer takes the concatenated tokens, $[\mathbf{x};\mathbf{z}]$, as input and produces latent representations $\mathbf{h} \in \mathbb{R}^{(N-M) \times H}$, with a dimension of $H$ from only the latent tokens:
\hot{Within each patch, we obtain a sequence of $N=16$ tokens $\mathbf{X} \in \mathbb{R}^{N \times D}$. During training, we randomly mask $M$ tokens and feed only the remaining visible tokens $\mathbf{x} \in \mathbb{R}^{(N-M) \times D}$ into the Transformer blocks of the encoder. The encoder transformer produces latent representations (\tikz\draw[thick, fill=repred] (0,0) rectangle (0.18,0.18);) $\mathbf{h} \in \mathbb{R}^{(N-M) \times H}$, preserving the number of visible tokens while mapping them into a latent space of dimension $H$:}

% \begin{equation}
% \mathbf{h} = \text{Encoder}([\mathbf{x}; \mathbf{z}]).
% \end{equation}
\begin{equation}
\hot{\mathbf{h} = \text{Encoder}(\mathbf{x}), \quad \mathbf{h} \in \mathbb{R}^{(N-M) \times H}.}
\end{equation}

% The obtained latent representations $\mathbf{h}$, together with the learned embeddings of masked tokens $\mathbf{e} \in \mathbb{R}^{M \times H}$, are then fed into the decoder to reconstruct the original distance matrices:
\hot{The obtained latent representations $\mathbf{h}$, together with $M$ learnable mask embeddings $\mathbf{e} \in \mathbb{R}^{M \times H}$, are arranged according to their original token positions and fed into the decoder to reconstruct the complete token sequence:}

% \begin{equation}
%     \hat{\mathbf{x}} = \text{Decoder}([\mathbf{h}; \mathbf{e}]),
% \end{equation}
\begin{equation}
\hot{\hat{\mathbf{X}} = \text{Decoder}(\text{Restore}([\mathbf{h}; \mathbf{e}])),}
\end{equation}

% \noindent where $\hat{\mathbf{x}} \in \mathbb{R}^{N \times D}$ denotes the reconstructed original distance matrices.
\hot{\noindent where $\text{Restore}(\cdot)$ rearranges the visible representations and mask embeddings into their original token positions, and $\hat{\mathbf{X}} \in \mathbb{R}^{N \times D}$ denotes the reconstructed token sequence corresponding to the original distance matrices.}

% During training, the reconstruction loss is computed only from $\mathbf{e}$ (\tikz\draw[thick, fill=learnableblue] (0,0) rectangle (0.18,0.18);). Specifically, we minimize the mean squared error between the reconstructed tokens and the original tokens at these positions:
\hot{During training, the reconstruction loss is computed only at the masked positions (\tikz\draw[thick, fill=learnableblue] (0,0) rectangle (0.18,0.18);). Specifically, we minimize the mean squared error between the reconstructed tokens and the original tokens over the set of masked positions \textit{M}, where $|\textit{M}|=\text{M}$:}

% \begin{equation}
%     \text{Loss} =\frac{1}{|\mathbf{e}|}\sum_{i \in \mathbf{e}}\left\|\mathbf{x}_i - \hat{\mathbf{x}}_i\right\|_2^2 .
% \end{equation}
\begin{equation}
\hot{\text{Loss} = \frac{1}{\text{M}}\sum_{i \in \textit{M}}\left\|\mathbf{X}_i - \hat{\mathbf{X}}_i\right\|_2^2.}
\end{equation}

% The decoder is only used during the training stage to reconstruct the distance matrices. After training, we discard the decoder and use only the encoder to generate the final flow patch representations. When used in our framework, all tokens are fed into the encoder without masking.
\hot{The decoder is only used during training to reconstruct the original token sequence corresponding to the distance matrices. After training, we discard the decoder and retain only the encoder to generate the final flow patch representations. For downstream representation, we set $M=0$ and feed all $N$ tokens into the encoder without masking to obtain the complete latent representations.}

\begin{figure}
    \centering
    \includegraphics[width=1\linewidth]{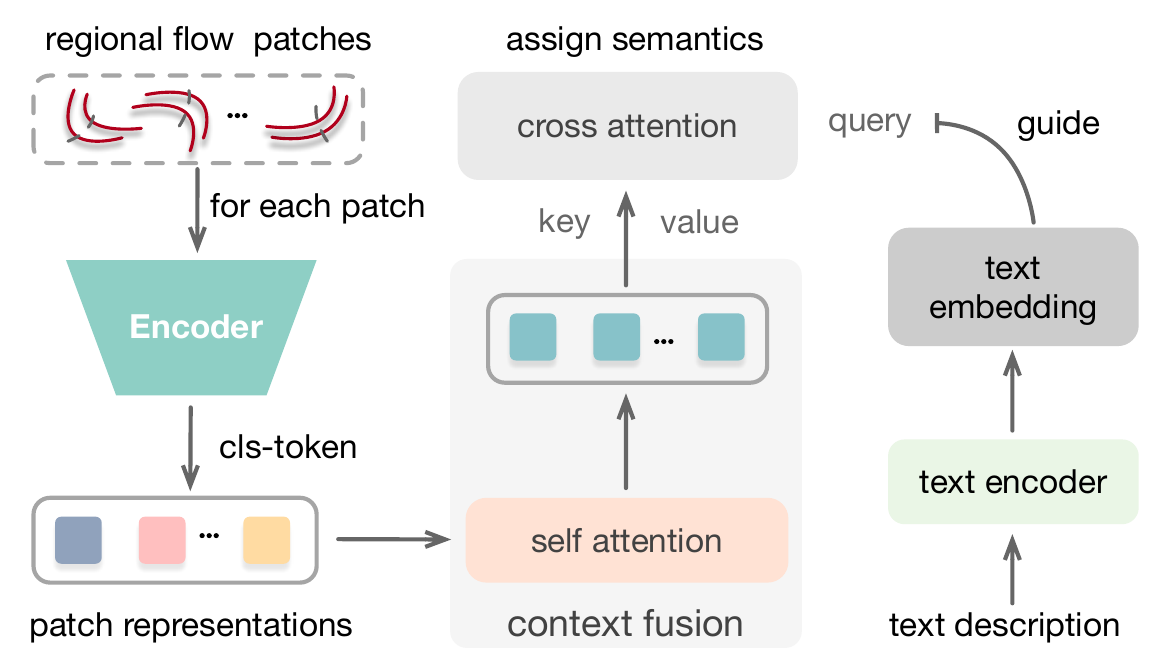}
    \caption{Context-aware flow pattern retrieval. Flow patches are first encoded into patch representations, which are further refined through self-attention to capture contextual relationships among patches. Based on these context-aware representations, a cross-attention mechanism is applied to model the interaction between flow patch representations and textual queries, where the text embedding serves as the query to attend to relevant flow patches.}
    \label{fig:retrieval}
\end{figure}

\subsection{Context-Aware Representation for Retrieval}
\label{subsection:context-aware}

To capture context-dependent flow semantics, we extend isolated flow patch representations by incorporating information from neighboring patches. The semantic interpretation of a flow patch may depend on the spatial configuration of its surrounding patches. As a result, geometrically similar patches may correspond to different flow patterns under different local configurations. This context dependence is particularly important for text-to-flow retrieval, where a textual query may refer to a regional pattern formed by multiple patches rather than an isolated patch. Previous studies~\cite{zhang2026semantic,huang2022flownl} have demonstrated the feasibility of matching textual queries with independently represented streamline segments based on geometric or structural features. However, regional flow patterns may depend on the spatial relationships among multiple neighboring patches, making independent patch-to-text matching insufficient.
We therefore model neighboring patches jointly before establishing their correspondence with textual queries.

\textbf{Contextual aggregation.}
To account for these spatial relationships, we construct a local neighborhood for each patch and update its representation by aggregating information from neighboring patches, following the general principle of local feature aggregation~\cite{zhao2021pointtransformer}. We instantiate this local aggregation using self-attention~\cite{vaswani2017attention} to model relationships among neighboring flow patches, as shown in~\cref{fig:retrieval}.
Let $\mathbf{h} \in \mathbb{R}^{D}$ denote the representation of the flow patch, and $\mathbf{H} \in \mathbb{R}^{N \times D}$ be the set of patch representations within a local context. Within each patch, the underlying representation is derived from a sequence of streamline tokens. To enable efficient modeling at the patch level, we aggregate these sequence features into a single token representation. Specifically, we adopt a CLS token to summarize each patch, which serves as its global representation in the subsequent context modeling~\cite{he2022mae,yu2022coca}.

% To implement the contextual fusion mechanism, we employ a position-aware self-attention formulation that computes the self-attention scores as follows:
We implement contextual fusion using position-aware self-attention, with the attention weights computed as follows:
\begin{equation}
\alpha_{ij} = \text{softmax} \left( \text{attn}(\mathbf{h}_i, \mathbf{h}_j) + \delta_{ij} \right),
\end{equation}

\noindent where $\alpha_{ij}$ denotes the attention weight measuring the contribution of patch $j$ to patch $i$, and $\text{attn}(\mathbf{h}_i, \mathbf{h}_j)$ computes the feature compatibility between the two patches. The term $\delta_{ij}$ represents a learnable relative positional bias that encodes the spatial relationship between patches. The softmax operation is applied to normalize the attention weights.
Specifically, the positional term $\delta_{ij}$ is defined based on the relative offset between patches:

\begin{equation}
\delta_{ij} = \theta(\mathbf{p}_i - \mathbf{p}_j),
\end{equation}

\noindent where $\mathbf{p}_i$ and $\mathbf{p}_j$ denote the 3D coordinates of patches $i$ and $j$, respectively. These coordinates are computed as the mean positions of all control points within each patch, obtained by averaging the pointwise coordinates of the streamlines. 
% This representation captures the overall spatial location of a patch, while implicitly reflecting its dominant semantic and geometric structure.
This centroid provides a compact estimate of the spatial relationship between neighboring patches.
% The function 
% $\theta(\cdot)$ is implemented as a learnable mapping that transforms relative positions into embedding vectors.
% This formulation allows the model to explicitly encode spatial relationships between patches. By incorporating $\delta_{ij}$ into the attention computation, the model can adapt its aggregation weights based on both feature similarity and the spatial configuration of the local context, thereby enabling the learning of semantic representations for flow patterns formed by spatially correlated structures.
The function $\theta(\cdot)$ is implemented as an MLP that maps the relative offset between two patches to a learnable positional bias. This bias explicitly incorporates spatial relationships into the attention computation, allowing the aggregation weights to depend on both patch-feature compatibility and the spatial configuration of the local neighborhood.
By incorporating $\delta_{ij}$ into the attention computation, the aggregation weights depend on both patch-feature compatibility and the spatial configuration of the local neighborhood, producing context-aware representations of regional flow patterns.
The resulting representations encode each patch together with its local spatial context and are subsequently matched with textual queries in the text-to-flow retrieval module.

\begin{figure}[h]
    \centering
    \includegraphics[width=1\linewidth]{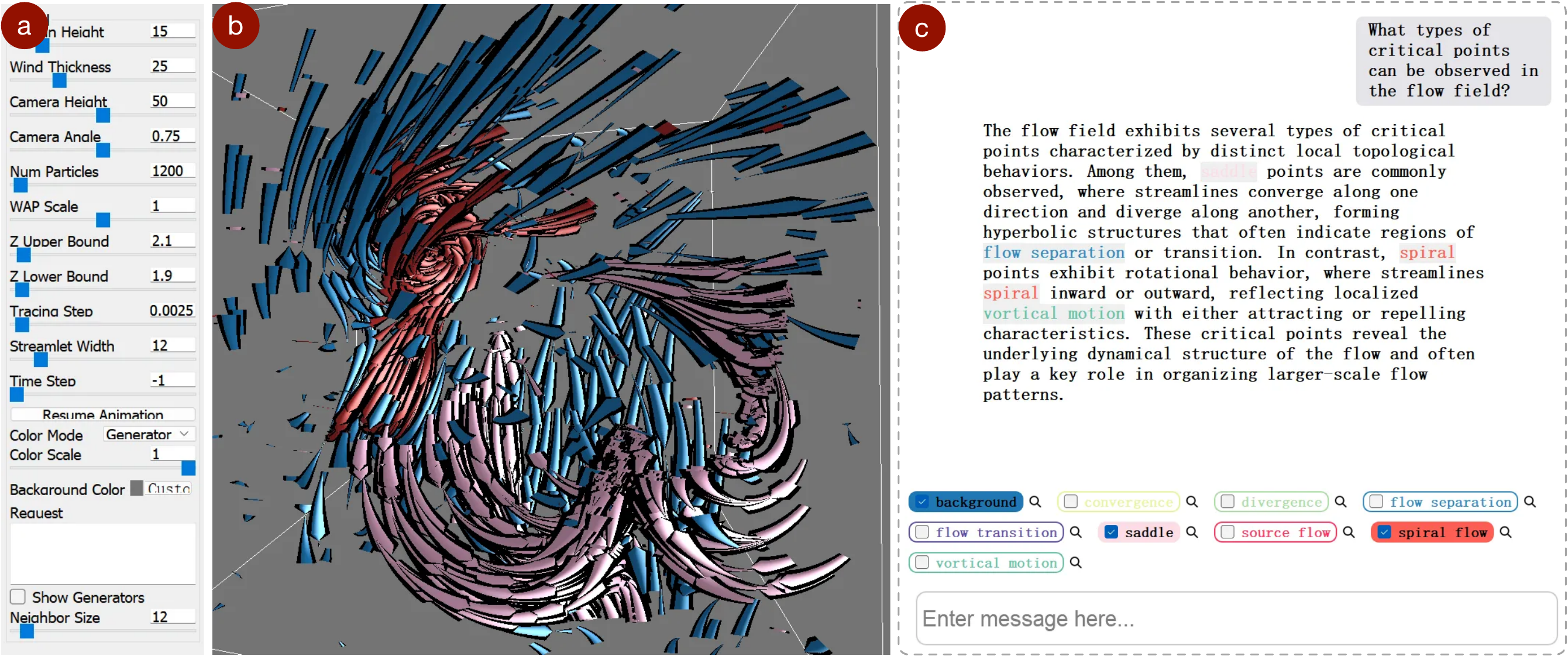}
    \caption{The interactive interface consists of three coordinated views: (a) the control panel for visualization settings, (b) the flow view for inspecting retrieved regional structures, and (c) the chat view for semantic querying and refinement.}
    \label{fig:interface}
\end{figure}

\subsection{Semantic Alignment with Language Models}

We adapt the semantic alignment framework from previous work~\cite{zhang2026semantic} to the proposed regional flow representations, as illustrated in~\cref{fig:framework}. The flow-to-text generation module largely follows the previous design, whereas the text-to-flow retrieval module extends segment-level matching to the context-enhanced patch representations introduced in~\cref{subsection:context-aware}. Detailed architectures, training objectives, and implementation settings for both modules are provided in the appendix~\ref{app:alignment}.

\textbf{Flow-to-text generation.} We follow the semantic alignment strategy by using a lightweight projector to map flow patch representations into the token embedding space of a language model. The projected tokens condition autoregressive text generation, and the model is adapted using the instruction-following and LoRA-based training strategy. The key difference is that the language model is conditioned on regional flow patch representations rather than individual streamline segments.

\textbf{Text-to-flow retrieval.} The prior semantic alignment framework matches textual queries with independently encoded streamline segments. Here, we retain this basic alignment strategy but apply it to the context-enhanced patch representations obtained through contextual aggregation, as shown in~\cref{fig:retrieval}.
The textual embedding serves as the query, while the context-enhanced patch representations provide the keys and values. Cross-attention~\cite{carion2020DETR,alayrac2022flamingo,li2023blip2} assigns query-dependent weights to the patches, allowing the model to identify regional flow structures that are most relevant to the textual description. We retain the contrastive alignment objective to optimize the correspondence between textual queries and their associated regional flow patch sets.

\begin{figure*}[ht]
    \centering
    \includegraphics[width=\linewidth]{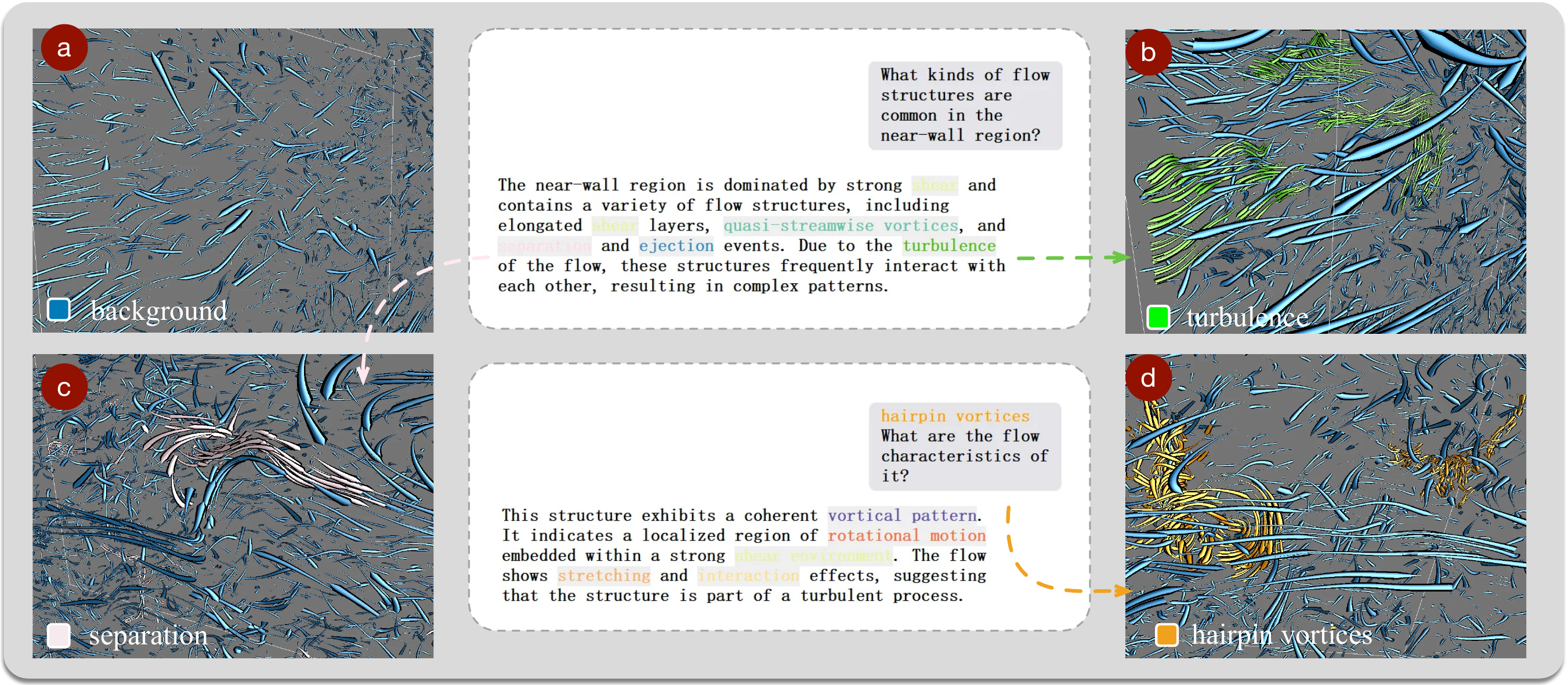}
    \caption{The key visualization results are shown through a case study using the turbulent flow field data. The blue streamlets correspond to the background flow, while the highlighted streamlets in different colors correspond to the relevant flow patterns.}
    \label{fig:case1}
\end{figure*}

\subsection{Interactive Interface}

The interactive interface provides a unified environment for natural language querying and direct visual exploration of flow data. It allows users to formulate semantic queries, examine the retrieved flow structures in their spatial context, and adjust the visualization according to their analytical needs. As illustrated in~\cref{fig:interface}, the interface consists of three coordinated views arranged from left to right: the control panel, the flow view, and the chat view.

% \begin{figure}[h]
%     \centering
%     \includegraphics[width=1\linewidth]{figures/interface.pdf}
%     \caption{The interactive interface consists of three coordinated views: (a) the control panel for visualization settings, (b) the flow view for inspecting retrieved regional structures, and (c) the chat view for semantic querying and refinement.}
%     \label{fig:interface}
% \end{figure}

The control panel provides standard visualization controls, including color schemes, particle density, streamlet width, and viewing parameters. The flow view displays the flow field and highlights the regional structures returned by semantic queries. It is updated in response to both direct user manipulation and language-based commands.
The chat view supports natural language-based exploration. Users can describe a target flow pattern through free-form queries, optionally supplemented with predefined flow pattern tags. The system retrieves relevant flow patches based on the query and highlights them in the flow view, allowing users to inspect their spatial locations and surrounding context. Key concepts extracted from system responses are further presented as interactive tags, which can be reused to refine subsequent queries and explore related flow structures.
The three views work together to support an iterative exploration process. Users begin by entering a semantic query in the chat view and then examine the retrieved flow patches in the flow view. They can adjust the visualization parameters to better reveal the structures of interest and revise the query based on their observations. The supplementary video provides a detailed demonstration of the interactions and animation effects.

% \begin{figure*}[ht]
%     \centering
%     \includegraphics[width=0.95\linewidth]{figures/case1.pdf}
%     \caption{The key visualization results are shown through a case study using the turbulent flow field data. The blue streamlets correspond to the background flow, while the highlighted streamlets in different colors correspond to the relevant flow patterns.}
%     \label{fig:case1}
% \end{figure*}

\section{Results and Evaluation}

In this section, we present two case studies along with additional analyses for evaluation. We employ a natural language-based interactive interface to explore complex flow fields. Natural language queries, combined with concise interactive operations, provide semantic correspondence between flow structures and language and derive insights from the data. 

\begin{figure*}
    \centering
    \includegraphics[width=\linewidth]{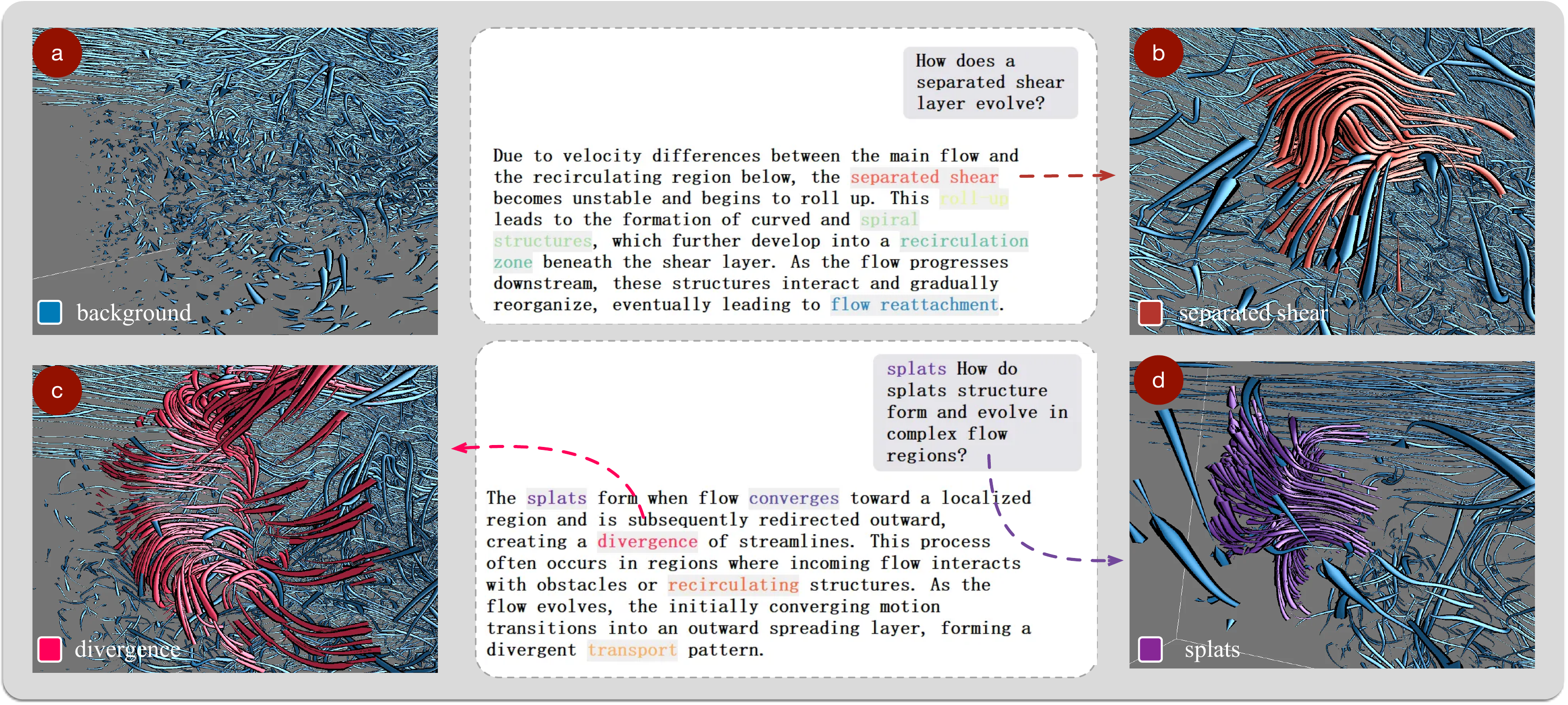}
    \caption{The key visualization results are shown through a case study using the back-facing step flow field data. The blue streamlets correspond to the background flow, while the highlighted streamlets in different colors correspond to the relevant flow patterns.}
    \label{fig:case2}
\end{figure*}

\subsection{Case Study on Turbulent Couette Flow}

\hot{In this case, we aim to locate coherent flow structures within complex near-wall turbulence and examine their geometric and physical characteristics. To this end, we use a vector field dataset from a numerical simulation of stress-driven turbulent Couette flow~\cite{li2019Couetteflow}, which exhibits complex flow behaviors and coherent structures near boundary regions, providing a suitable setting for regional flow pattern exploration.}

As shown in~\cref{fig:case1}~(a), the flow field exhibits highly complex and dense streamline structures, especially near the boundary regions. Numerous elongated and intertwined flow patterns (\tikz\draw[thick, fill=background] (0,0) rectangle (0.18,0.18);) can be observed, forming intricate local structures with varying orientations and scales. The overall visualization reveals a mixture of coherent structures and disordered regions, reflecting the turbulent nature of the flow.
To further examine near-wall flow behavior, we query the system with ``What kinds of flow structures are common in the near-wall region?'', as shown in~\cref{fig:case1}. The system states that the near-wall region is dominated by strong shear and highlights several characteristic structures, including elongated shear layers, quasi-streamwise vortices, and intermittent ejection and turbulence events.
Based on the textual description, we further explore the identified flow structures through visualization. In particular, we select the keyword ``turbulence'' to highlight regions that exhibit strong turbulent behaviors, as shown~\cref{fig:case1}~(b). 
% This allows us to visually verify the areas where complex interactions occur.
\rev{This allows us to locate and inspect candidate regions with complex streamline configurations within the dense flow field.}
The highlighted regions reveal clusters of densely packed and irregular streamline patterns, which correspond to areas with strong fluctuations and interactions among flow structures (\tikz\draw[thick, fill=green] (0,0) rectangle (0.18,0.18);).

Building on the identification of turbulent regions, we further analyze the underlying flow behavior in these areas. In near-wall turbulence, strong shear and the associated sweep and ejection events often lead to flow separation phenomena, where the flow detaches from the surface and forms complex structures.
Motivated by this observation, we shift our focus to separation by querying the system with the keyword ``separation'', and visualize the corresponding regions as shown in~\cref{fig:case1}~(c).
The highlighted regions exhibit prominent curved streamline structures that deviate from the surrounding flow. These streamlines (\tikz\draw[thick, fill=piggypink] (0,0) rectangle (0.18,0.18);) bend and spread outward, forming locally organized patterns that stand out from the more uniform background. In several regions, the flow appears to cluster into arch-like or sweeping shapes, indicating noticeable changes in flow direction.

Following the identification of regional flow patterns, we further investigate whether more structured vortical features are present in these regions.
In particular, separation in near-wall turbulent flows is often associated with the formation of hairpin vortices~\cite{zafar2024hairpin}. We note that vortical structures can also be identified by prior semantic-based approaches~\cite{huang2022flownl,zhang2026semantic}, especially at small scales where individual streamlines exhibit local swirling patterns. \textbf{In such cases, simple vortex-like features can be captured based on the geometry of single streamline segments.
However, more complex structures such as hairpin vortices emerge from the coordinated behavior of multiple streamlines and exhibit a characteristic spatial organization that cannot be captured by isolated streamline analysis.} Moreover, directly identifying such structures in a flow field is challenging in practice, as randomly seeded streamline tracing often produces fragmented and unstructured patterns, making it difficult to locate coherent high-level features.
Motivated by this connection, we query the system for ``hairpin vortices'' and visualize the corresponding regions, as shown in~\cref{fig:case1}~(d). The highlighted structures reveal distinct arched and looping patterns (\tikz\draw[thick, fill=orangepeel] (0,0) rectangle (0.18,0.18);), with coherent bundles of streamlines that resemble characteristic shapes. These patterns emerge from the regions of complex flow behavior, demonstrating a progression from general turbulence to more structured flow phenomena. 

\textbf{Further Analysis.} To further interpret the structures, we query the system with ``What are the flow characteristics of hairpin vortices?'', as shown in~\cref{fig:case1}. The interface highlights coherent vortical motion and its association with strong shear. We further examine the retrieved regions using derived physical quantities that are not involved in semantic retrieval, but serve as complementary evidence for interpreting the geometric structures.
For the retrieved hairpin-vortex structure, the median vorticity magnitude is 71\% higher than in the local background, while the fraction of $Q>0$ samples increases from 30.9\% to 61.8\%, indicating a pronounced rotational region. More importantly, the Q2 fraction increases from 33.4\% to 44.9\%, and its Reynolds-stress contribution rises from 0.542 to 0.894, with stronger Q2 activity appearing around the sides of the vortical structure. Together with the arched multi-streamline geometry in~\cref{fig:case1}, these observations are consistent with the characteristic organization of a hairpin vortex.

\subsection{Case Study on Back-Facing Step Flow}

\hot{In this case, we aim to examine how the framework helps identify and distinguish representative geometry-induced flow structures in a backward-facing step flow. To this end, we apply our framework to a vector field dataset of flow over a backward-facing step~\cite{niemann2016bfs}. This configuration introduces a sudden geometric expansion, leading to characteristic flow behaviors such as separation, recirculation, and subsequent reattachment downstream of the step~\cite{nsonga2019detection}. The resulting flow field exhibits complex interactions between separated shear layers and recirculating regions, providing a suitable setting for exploring geometry-induced regional flow patterns.}

% We further apply our framework to a vector field dataset of flow over a backward-facing step~\cite{niemann2016bfs}. This configuration introduces a sudden geometric expansion, leading to characteristic flow behaviors such as separation, recirculation, and subsequent reattachment downstream of the step~\cite{nsonga2019detection}. The resulting flow field exhibits complex interactions between separated shear layers and recirculating regions, providing a representative scenario for exploring geometry-induced flow patterns.

% We show the visualization results for this data in~\cref{fig:case2}~(a), the flow field exhibits a clear structural transition induced by the backward-facing step.
\rev{As shown in~\cref{fig:case2}~(a), the flow field exhibits a clear structural transition induced by the backward-facing step, making it difficult to manually isolate downstream patterns of interest from the dense streamline visualization.}
Upstream of the step, the streamlines are relatively uniform and aligned, while downstream regions display highly irregular and scattered patterns. The sudden expansion leads to a noticeable disruption of the flow, resulting in fragmented and disordered streamline structures (\tikz\draw[thick, fill=background] (0,0) rectangle (0.18,0.18);) that indicate complex flow behaviors in the wake region.

% The irregular and fragmented flow patterns observed downstream suggest the presence of strong flow separation induced by the geometric expansion. In particular, such disturbances are often associated with the formation of separated shear layers that develop from the step edge and evolve downstream.
\rev{The irregular downstream structures suggest that a key analysis question is how the separated shear layer develops after the sudden geometric expansion. Such disturbances are commonly associated with shear layers that emerge near the step edge and evolve downstream.}
Motivated by this observation, we query the system with ``separated shear'' and visualize the corresponding regional streamlines, as shown in~\cref{fig:case2}~(b). The highlighted regions reveal the development of the separated shear layer. The streamlines (\tikz\draw[thick, fill=sunsetorange] (0,0) rectangle (0.18,0.18);) form a coherent bundle that originates and extends downstream, gradually bending and rolling up into curved structures. Velocity differences between the main flow and the recirculating region lead to instability and roll-up of the shear layer.
To further analyze the flow behavior, we query the system with ``How does a separated shear layer evolve?'', as shown in~\cref{fig:case2}. The system explains that velocity differences between the main flow and the underlying recirculating region induce instability in the separated shear layer, causing it to roll up into curved and spiral structures. Building on this response, we can interpret the visualization more systematically. The highlighted streamlines exhibit coherent curved patterns that reflect the roll-up process, while the emergence of spiral-like structures indicates the development of a recirculation zone beneath the shear layer. As the flow progresses downstream, these structures interact and gradually reorganize, suggesting the transition toward flow reattachment.

Based on the understanding of shear layer evolution, we further analyze the flow behavior induced by the backward-facing step. As the flow encounters the sudden geometric expansion, it undergoes rapid deceleration and lateral spreading, leading to divergent motion in the downstream region. We therefore query the system with ``divergence'' and visualize the corresponding streamlets, as shown in~\cref{fig:case2}~(c). The highlighted streamlines (\tikz\draw[thick, fill=radicalred] (0,0) rectangle (0.18,0.18);) spread outward from the step region, forming fan-like structures with noticeable separation between neighboring trajectories. We then examine a more localized form of this spreading behavior by querying ``splats'', as shown in~\cref{fig:case2}~(d). The highlighted structures (\tikz\draw[thick, fill=purpleheart] (0,0) rectangle (0.18,0.18);) form concentrated streamline bundles that flatten and spread outward near the surface. When asked ``How do splat structures form and evolve in complex flow regions?'', the system describes splats as localized structures in which converging flow is redirected outward.

\textbf{Further Analysis.}
We further quantify the distinction between the retrieved divergence and splat structures. \textbf{Divergence is characterized by broader trajectory spreading, whereas splats exhibit a more localized transition from wall-normal impingement to tangential expansion.}
For the divergence structure, the streamline-bundle width increases by 2.05$\times$, compared with 0.65$\times$ for nearby non-candidate patches, indicating sustained separation of neighboring trajectories. In contrast, the splat structure shows a clear wall-normal-to-tangential redirection, with the normal velocity fraction decreasing from 0.922 to 0.131 and 53.4\% of the region exhibiting simultaneous normal compression and tangential expansion, compared with 18.0\% in the local background. These measurements provide physical support that the retrieved regional structures are consistent with the semantics.

% \subsection{Additional Analysis}

\subsection{Latent Representation Analysis}

% To better understand the role of flow patch representation learning in our framework, we investigate how the quality and properties of flow patch embeddings influence semantic alignment performance. Similar to prior studies on latent space learning~\cite{chen2025maetok,wang2024graphllm}, the effectiveness of downstream tasks is largely determined by the quality of the learned representation space.
% In our framework, flow patches are encoded into latent embeddings whose utility critically depends on both discriminability and semantic consistency. This challenge is particularly pronounced for complex flow phenomena, which often exhibit multi-modal and context-dependent characteristics arising from interactions across multiple streamlines and regions. Consequently, learning a well-structured embedding space that captures both the diversity and semantic organization of flow patterns is essential for supporting reliable generation and retrieval tasks.

\rev{To better understand the role of flow patch representation learning in our framework, we investigate the distributional properties of flow patch embeddings and their influence on semantic alignment training. Similar to prior studies on latent space learning~\cite{chen2025maetok,wang2024graphllm}, the quality of learned representations plays an important role in downstream tasks.
In our framework, flow patches are encoded into latent embeddings that characterize their geometric and regional structures. This challenge is particularly pronounced for complex flow phenomena, which often exhibit diverse and context-dependent characteristics arising from interactions across multiple streamlines and regions. Consequently, learning representations that capture these structural variations is important for subsequent semantic alignment and retrieval.}

% \textbf{Latent space and alignment behavior.}
% Building upon this observation, we employ Gaussian Mixture Models (GMMs) to analyze the structure of the learned representation spaces. Specifically, we fit GMMs with varying numbers of components and compare their negative log-likelihood (NLL) across different encoders, where a lower NLL indicates better fitting quality.
% As shown in~\cref{fig:training_curves}~(a), we evaluate the fitting performance of AE, VAE, and MAE representations under different numbers of Gaussian components. We observe that the MAE representations achieve lower GMM fitting NLL under the same component configurations, indicating that their latent distribution can be more compactly modeled under the GMM assumption. Moreover, MAE requires fewer components to reach comparable quality, suggesting that its representation captures the underlying distribution with lower complexity and better organization.

\begin{figure}[h]
\centering

\begin{minipage}[t]{0.48\linewidth}
    \centering
    \includegraphics[width=\linewidth]{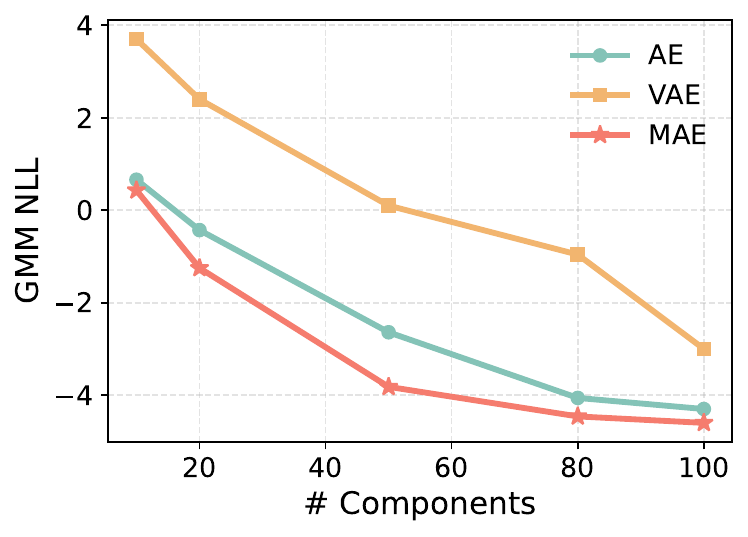}
    
    \vspace{2pt}
    {\small (a) GMM Loss}
    \label{fig:gmm_nll}
\end{minipage}
\hfill
\begin{minipage}[t]{0.48\linewidth}
    \centering
    \includegraphics[width=\linewidth]{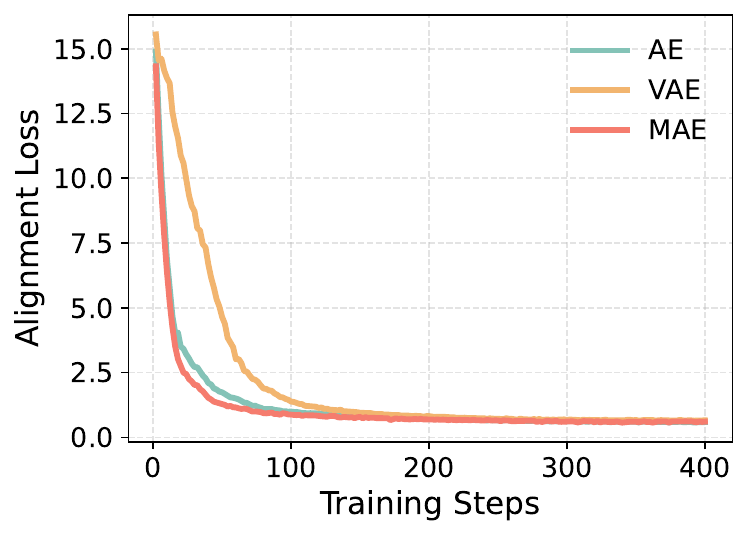}
    
    \vspace{2pt}
    {\small (b) Alignment Loss}
    \label{fig:alignment_loss}
\end{minipage}

\caption{Representation quality and alignment analysis. (a) GMM fitting on the latent space of AE, VAE and MAE patch encoders. MAE achieves lower GMM NLL with fewer components, indicating a more structured latent space. (b) MAE exhibits stable convergence in the text generation alignment loss.}
\label{fig:training_curves}

\end{figure}

\textbf{Latent space and alignment behavior.}
Building upon this observation, we employ Gaussian Mixture Models (GMMs) to analyze the structure of the learned representation spaces. Specifically, we fit GMMs with varying numbers of components and compare their negative log-likelihood (NLL) across different encoders, where a lower NLL indicates better fitting quality.
As shown in~\cref{fig:training_curves}~(a), we evaluate the fitting performance of AE, VAE, and MAE representations under different numbers of Gaussian components.
\hot{We observe that MAE representations achieve lower GMM fitting NLL under the same component configurations and require fewer components to reach comparable fitting quality. These results suggest that MAE produces a latent distribution that is more amenable to compact statistical modeling under the GMM assumption.}

% We further analyze the alignment behavior during training by comparing the alignment loss across different encoders. 
% As shown in~\cref{fig:training_curves}~(b), we track the alignment loss as a function of training steps for AE, VAE, and MAE representations.
% We observe that MAE achieves faster convergence and maintains a consistently lower alignment loss, especially in the early stages of training. This indicates that MAE facilitates more efficient alignment between flow representations and their corresponding semantic descriptions. Notably, the overall loss values of different methods tend to converge to a relatively similar range. This is because, in the text generation task, we jointly fine-tune the large language model alongside the projector, allowing the model to adapt and compensate during optimization.
% Nevertheless, MAE exhibits more stable training dynamics and reaches low-loss regions more rapidly, suggesting that it provides a more semantically structured representation space that is easier to align with language. These results highlight the advantage of MAE in enabling efficient and robust semantic alignment for downstream tasks.

We further analyze the alignment behavior during training by comparing the alignment loss across different encoders.
As shown in~\cref{fig:training_curves}~(b), we track the alignment loss as a function of training steps for AE, VAE, and MAE representations.
\hot{We observe that MAE achieves faster convergence and maintains a consistently lower alignment loss, especially in the early stages of training, indicating more efficient optimization during semantic alignment.}
Notably, the overall loss values of different methods tend to converge to a relatively similar range.
\hot{In the text generation task, we jointly fine-tune the large language model alongside the projector, allowing the model to adapt to different representations during optimization.
Nevertheless, MAE exhibits more stable training dynamics and reaches low-loss regions more rapidly, suggesting that its representations provide a favorable starting point for language alignment. }

\begin{figure}[h]
\centering

\begin{subfigure}[t]{0.48\linewidth}
    \centering
    \includegraphics[width=\linewidth]{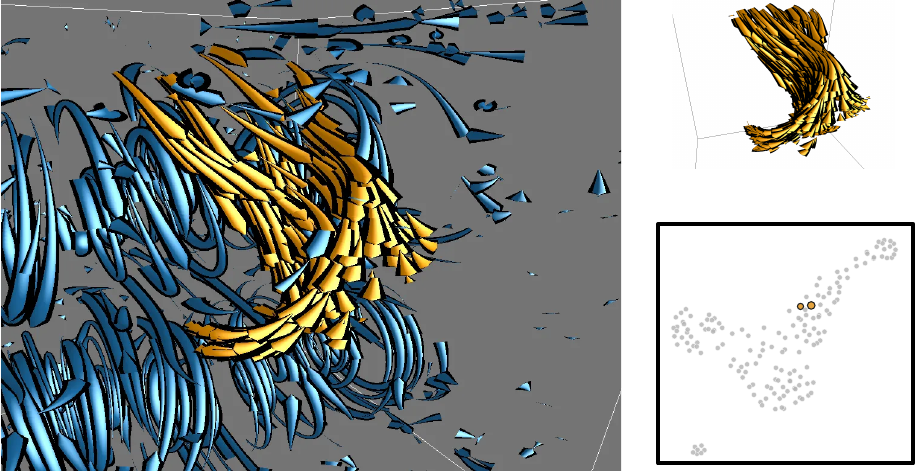}
    \caption{patch encoder}
    \label{fig:fig5}
\end{subfigure}
\hfill
\begin{subfigure}[t]{0.48\linewidth}
    \centering
    \includegraphics[width=\linewidth]{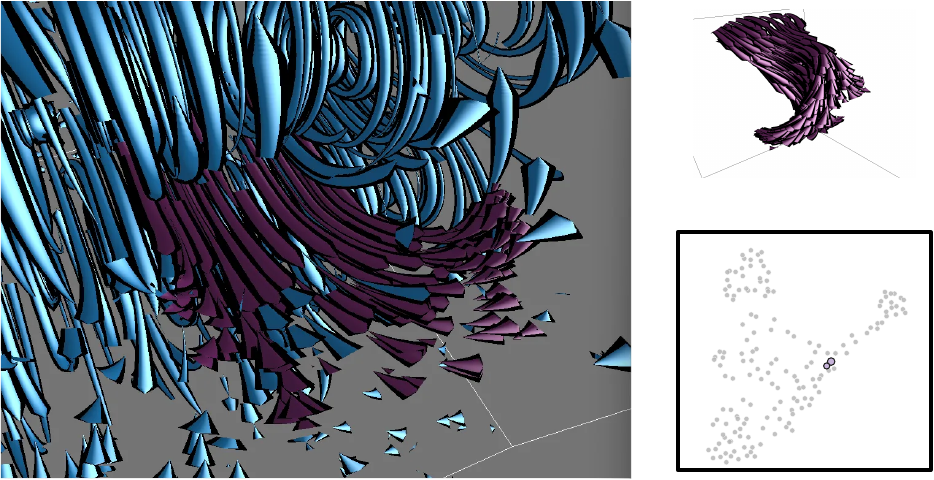}
    \caption{flow encoder}
    \label{fig:fig4}
\end{subfigure}
\caption{
Comparing flow patch representation methods using the two swirls dataset. The accompanying t-SNE projections visualize the corresponding latent spaces, where each point represents a flow patch.
}
\label{fig:patch_representation}
\end{figure}

\textbf{Patch-level representation comparison.}
We further compare our patch encoder with the flow encoder baseline~\cite{zhang2026semantic}, where individual streamlines are encoded independently and then pooled to form a patch representation.
\rev{As shown in~\cref{fig:patch_representation}, given a query patch, both methods retrieve similar patches based on cosine similarity in the learned latent space, aiming to assess how well their representations preserve regional streamline organization.
The retrieved examples suggest that our patch encoder produces matches with more consistent regional streamline configurations, whereas the pooled flow encoder exhibits greater variation in the spatial organization of retrieved patches.
The t-SNE projections further illustrate differences in the local arrangement of their learned representations.
These observations suggest that explicitly modeling inter-streamline relationships helps preserve regional geometric structures in the learned patch representations.}

\subsection{Quantitative Evaluation}

We provide a quantitative evaluation of both the learned flow patch representations and the text-to-flow retrieval module. We first assess whether the proposed patch encoder preserves regional structural similarity more effectively than the Flow Encoder baseline. We then compare the retrieval module with alternative designs to evaluate semantic retrieval accuracy, ranking quality, and computational efficiency.

\begin{table}[h]
\centering
\caption{Comparison of Hausdorff Distance, Chamfer Distance, and RMSE across the flow encoder baseline and our patch encoder.}
\label{tab:patch_matching_quality}
\small
\setlength{\tabcolsep}{4pt}
\begin{tabular}{llcc}
\rowcolor{gray!7}
\toprule
\textbf{dataset} & \textbf{metric} & \textbf{flow encoder} & \textbf{patch encoder} \\
\midrule

\multirow{3}{*}{two swirls}
& Hausdorff & $0.0923 \pm 0.0858$ & $0.0839 \pm 0.0821$ \\
& Chamfer   & $0.0558 \pm 0.0573$ & $0.0465 \pm 0.0488$ \\
& RMSE      & $0.0709 \pm 0.0706$ & $0.0599 \pm 0.0617$ \\
\midrule

\multirow{3}{*}{turbulent Couette flow}
& Hausdorff & $0.1404 \pm 0.0719$ & $0.1258 \pm 0.0675$ \\
& Chamfer   & $0.0903 \pm 0.0569$ & $0.0731 \pm 0.0459$ \\
& RMSE      & $0.1101 \pm 0.0613$ & $0.0906 \pm 0.0530$ \\
\midrule

\multirow{3}{*}{random--5cp}
& Hausdorff & $0.0946 \pm 0.0857$ & $0.0837 \pm 0.0692$ \\
& Chamfer   & $0.0454 \pm 0.0516$ & $0.0357 \pm 0.0334$ \\
& RMSE      & $0.0616 \pm 0.0631$ & $0.0498 \pm 0.0436$ \\
\midrule

\multirow{3}{*}{back-facing step flow}
& Hausdorff & $0.1225 \pm 0.0831$ & $0.1001 \pm 0.0737$ \\
& Chamfer   & $0.0656 \pm 0.0423$ & $0.0496 \pm 0.0357$ \\
& RMSE      & $0.0978 \pm 0.0605$ & $0.0677 \pm 0.0451$ \\
\bottomrule
\end{tabular}
\end{table}

\textbf{Patch matching quality.}
To quantitatively evaluate whether the learned latent representations preserve patch-level structural similarity, we compare our patch encoder with the flow encoder, which independently encodes each streamline and aggregates the resulting features through patch-level pooling. For each dataset, we randomly sample 100 query patches and retrieve the patches according to cosine similarity in the latent space.
We directly measure the structural discrepancy between each query patch and its retrieved patches. Each streamline is represented by its normalized intrinsic distance matrix together with its relative distance matrix, thereby removing the effect of absolute spatial position while retaining both streamline geometry and inter-streamline relationships. Hausdorff and Chamfer distances are computed between the two sets of streamline descriptors, while RMSE is calculated after optimal one-to-one streamline assignment. As shown in~\cref{tab:patch_matching_quality}, our patch encoder consistently achieves lower values than the flow encoder across all three metrics and all four datasets, indicating that explicitly modeling inter-streamline relationships yields latent neighborhoods with more similar regional flow structures.

\textbf{Retrieval performance.}
\rev{We further evaluate the text-to-flow retrieval module against five alternative representation and retrieval designs.}
\hot{Inference time is measured on an NVIDIA 4090 GPU with thirty candidate flow patches per query. We report the mean and maximum inference times across all evaluated queries under the same hardware and retrieval settings.}
The projection-based baseline directly matches textual embeddings with flow representations projected into the large language model space, providing a training-free similarity-based solution.
The autoregressive baseline formulates retrieval as sequential prediction of relevant flow tokens~\cite{ramesh2021dalle}, which provides greater modeling flexibility but incurs additional decoding cost.
\hot{The flow encoder baseline independently encodes streamlines and aggregates their features through pooling to obtain patch representations, following~\cite{zhang2026semantic}. We further remove positional encoding (w/o PE) to examine its contribution to regional structure representation.}
We also remove the self-attention module to evaluate the contribution of contextual aggregation.
Retrieval performance is measured using Recall@K (R@K) and Mean Reciprocal Rank (MRR). R@K measures whether a relevant flow pattern appears within the top-$K$ retrieved results, while MRR reflects how highly the first relevant result is ranked.
As shown in~\cref{tab:retrieval_comparison}, our method achieves the highest R@1, R@5, R@10, and MRR while maintaining comparable inference efficiency.
\hot{Replacing the patch encoder with the flow encoder substantially reduces retrieval performance, with R@1 dropping from 0.267 to 0.000 and MRR from 0.444 to 0.035. Removing positional encoding also degrades performance, reducing R@1 to 0.100 and MRR to 0.150. These results highlight the importance of jointly encoding streamline geometry and their spatial relationships within regional patches.}
\rev{Furthermore, removing self-attention reduces R@1 from 0.267 to 0.133 and MRR from 0.444 to 0.274, indicating that contextual aggregation improves the ranking of semantically relevant regional structures. The projection-based and autoregressive variants also exhibit lower retrieval accuracy, further supporting the effectiveness of the proposed representation and retrieval framework.}

\begin{table}[h]
\centering
\caption{\hot{Comparison of alternative representation and retrieval designs. We evaluate the effects of the patch encoder, positional encoding, and contextual modeling on semantic retrieval performance. Our method achieves the best results across all retrieval metrics.}}

\label{tab:retrieval_comparison}
\renewcommand{\arraystretch}{1.15}
\setlength{\tabcolsep}{5pt}
\small
\begin{tabular}{l c cccc c}
\toprule
\rowcolor{gray!7}
\textbf{method} 
& \textbf{\# params}
& \textbf{R@1} 
& \textbf{R@5} 
& \textbf{R@10} 
& \textbf{MRR} 
& \textbf{\makecell{time (ms) \\ (mean/max)}} \\

\midrule

projection-based           & 1.73B & 0.100 & 0.233 & 0.300 & 0.162 & 19.81/184.11 \\
autoregression         & 34.80M & 0.033 & 0.167 & 0.300 & 0.096 & 29.90/295.82 \\
flow encoder
& 24.32M & 0.000 & 0.033 & 0.067 & 0.035 & 11.49/228.22 \\
w/o PE
& 32.04M & 0.100 & 0.133 & 0.233 & 0.150 & 12.63/217.94 \\
w/o self-attention   & 31.31M & 0.133 & 0.467 & 0.600 & 0.274 & 15.01/203.41 \\

ours 
& 32.10M 
& 0.267 
& 0.700 
& 0.733
& 0.444 
& 15.21/215.05 \\
\bottomrule
\end{tabular}
\end{table}

\subsection{Qualitative Retrieval Analysis}

\begin{figure}[t]
\centering

% -------- Row 1 --------
\begin{minipage}[t]{0.24\textwidth}
    \centering
    \begin{tikzpicture}
        \definecolor{customcolor}{HTML}{ff9f00}
        \node[anchor=south west,inner sep=0] (img) at (0,0) 
            {\includegraphics[width=\textwidth]{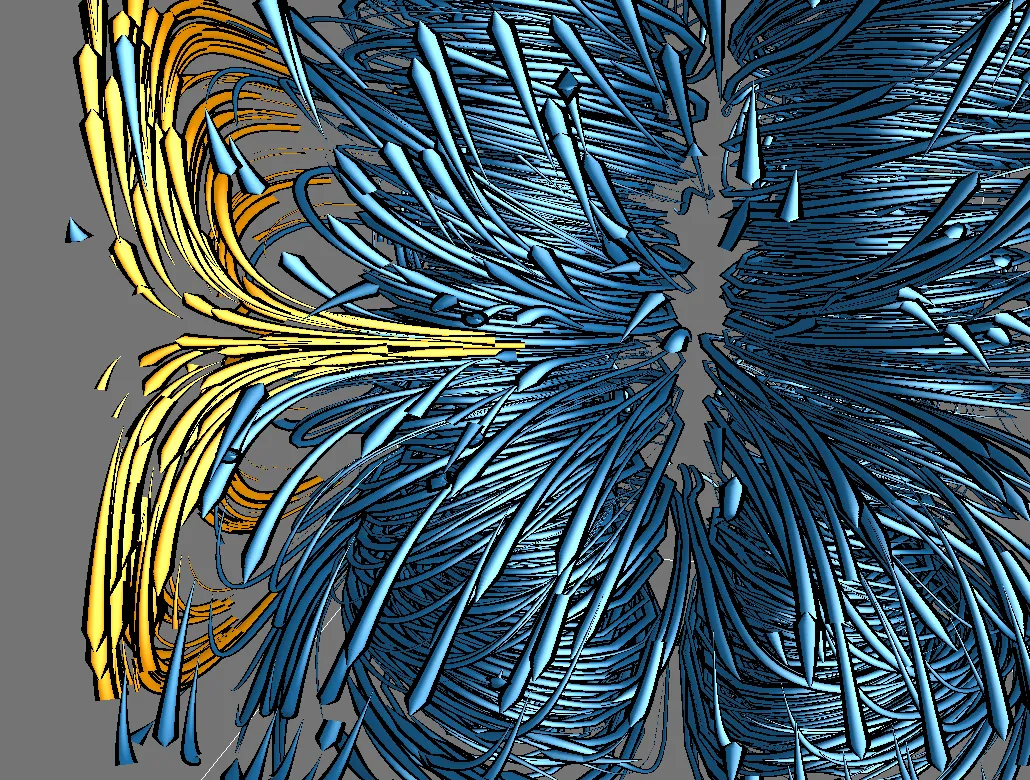}};
        \begin{scope}[x={(img.south east)},y={(img.north west)}]
            \draw[fill=customcolor, draw=white, line width=1pt] (0.1,0.08) rectangle (0.14,0.14);
            \node[anchor=west, text=white, font=\Large] at (0.15,0.10) {splat};
        \end{scope}
    \end{tikzpicture}
    \vspace{2pt}
    {\footnotesize (a) \textit{``splat''}, 0.372}
\end{minipage}
\hfill
\begin{minipage}[t]{0.24\textwidth}
    \centering
    \begin{tikzpicture}
        \definecolor{customcolor}{HTML}{b19cd9}
        \node[anchor=south west,inner sep=0] (img) at (0,0) 
            {\includegraphics[width=\textwidth]{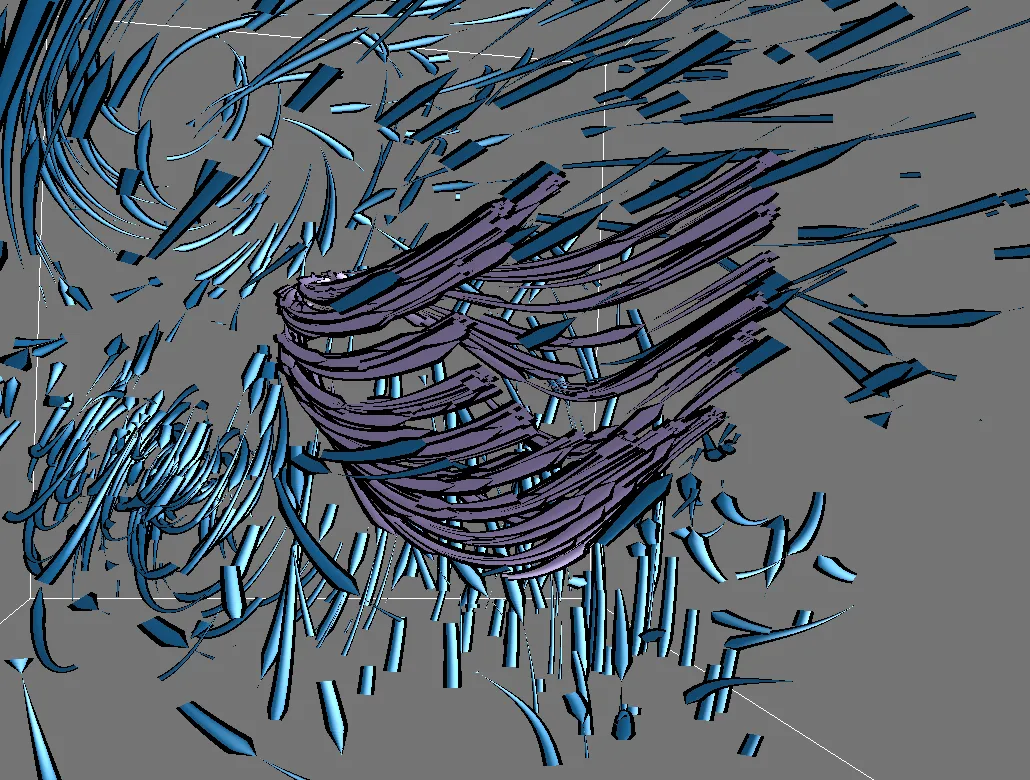}};
        \begin{scope}[x={(img.south east)},y={(img.north west)}]
            \draw[fill=customcolor, draw=white, line width=1pt] (0.1,0.08) rectangle (0.14,0.14);
            \node[anchor=west, text=white, font=\Large] at (0.15,0.10) {source};
        \end{scope}
    \end{tikzpicture}

    \vspace{2pt}
    {\footnotesize (b) \textit{``source''}, 0.1889}
\end{minipage}

\vspace{0.4em}

% -------- Row 2 --------
\begin{minipage}[t]{0.24\textwidth}
    \centering
    \includegraphics[width=\textwidth]{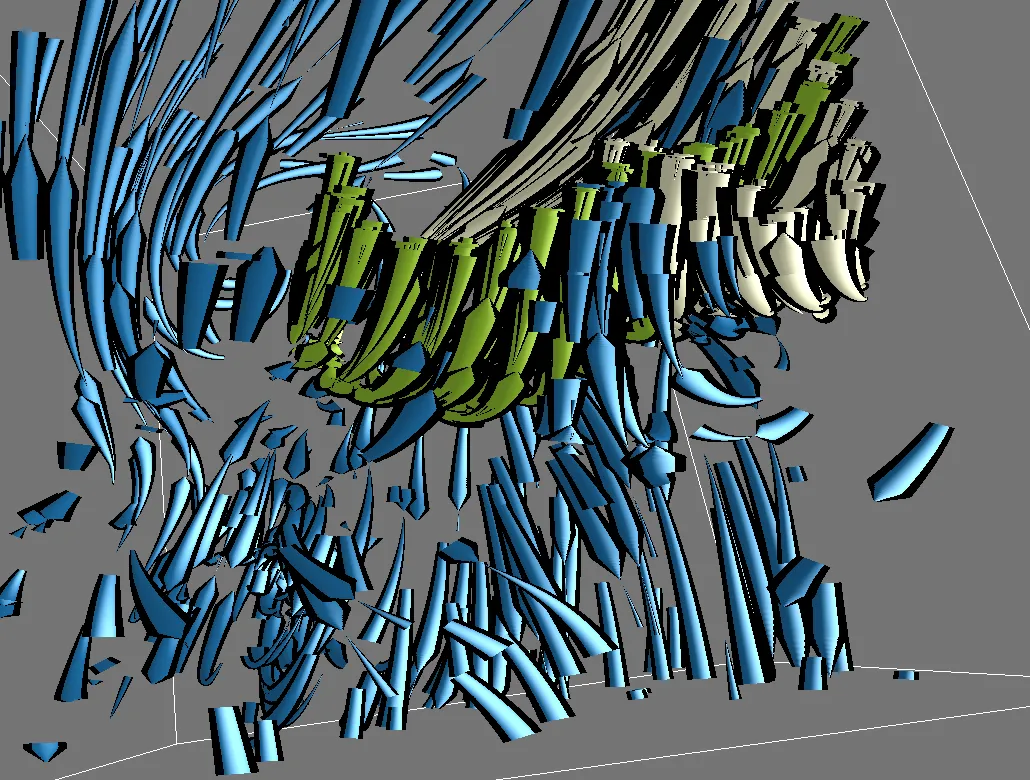}

    \vspace{2pt}
    {\footnotesize (c) \textit{``saddle''} without context}
\end{minipage}
\hfill
\begin{minipage}[t]{0.24\textwidth}
    \centering
    \begin{tikzpicture}
        \definecolor{customcolor1}{HTML}{9acd32}
        \definecolor{customcolor2}{HTML}{fafad2}

        \node[anchor=south west,inner sep=0] (img) at (0,0) 
            {\includegraphics[width=\textwidth]{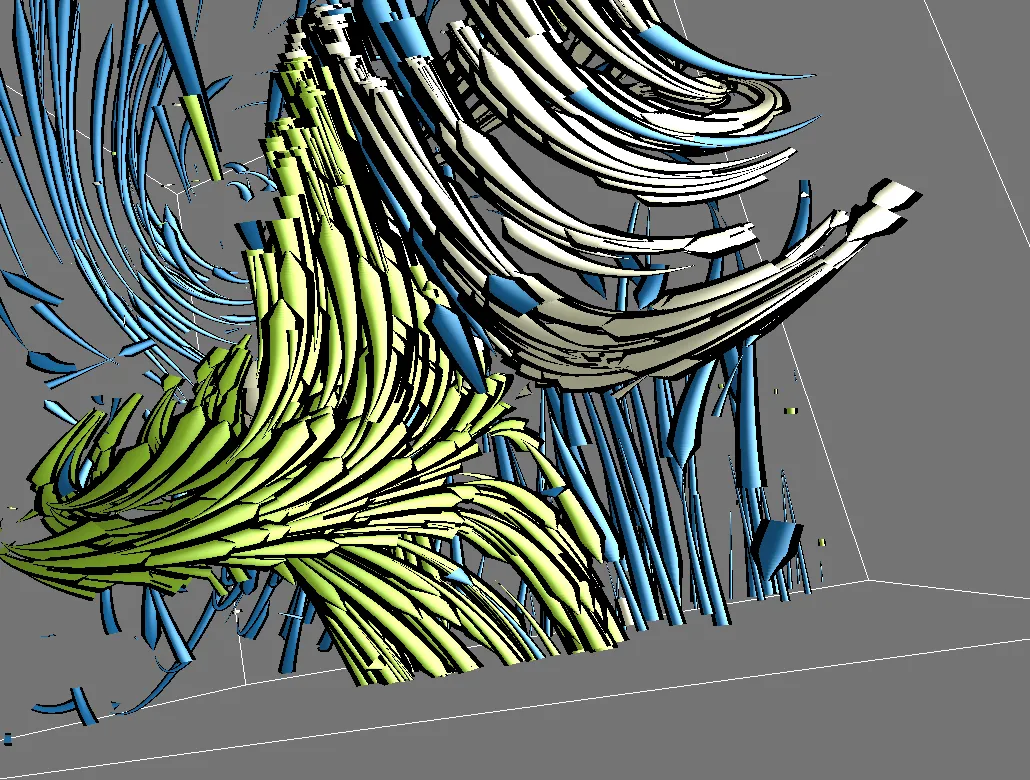}};

        \begin{scope}[x={(img.south east)},y={(img.north west)}]

            % icon 1
            \draw[fill=customcolor1, draw=white, line width=1pt] 
                (0.1,0.08) rectangle (0.14,0.14);

            % icon 2
            \draw[fill=customcolor2, draw=white, line width=1pt] 
                (0.15,0.08) rectangle ++(0.04,0.06);

            % label
            \node[anchor=west, text=white, font=\Large] 
                at (0.25,0.10) {saddle};

        \end{scope}
    \end{tikzpicture}

    \vspace{2pt}
    {\footnotesize (d) \textit{``saddle''}, 0.3537 and 0.3016}
\end{minipage}

\caption{Visualization of retrieval results for regional flow structures. The splat and source examples show retrieval based on local regional geometry, while the saddle comparison highlights the role of contextual modeling in capturing semantic patterns.}
\label{fig:similarity}

\end{figure}

The representative results in~\cref{fig:similarity} provide a qualitative view of how semantic similarity is reflected in the learned retrieval space. For patterns with distinctive local regional geometry, such as ``splat'' and ``source'', the retrieved patches exhibit streamline organizations that are directly consistent with the corresponding textual concepts. Their absolute similarity scores differ, suggesting that the scores should be interpreted primarily for ranking rather than as a fixed measure of semantic strength.
The ``saddle'' query further reveals the role of contextual modeling. Without contextual aggregation, the retrieved result captures only a locally curved structure and does not recover the coordinated regional organization required for a saddle pattern, as shown in~\cref{fig:similarity}~(c). With contextual modeling, the retrieval identifies neighboring regions whose combined arrangement forms the characteristic saddle configuration in~\cref{fig:similarity}~(d). The two relevant regions receive similarity scores of 0.3537 and 0.3016, indicating that the model can associate a single textual query with multiple spatially related patches. This comparison shows that the learned similarity is not determined solely by the geometry of an isolated patch, but can also reflect semantic structures that emerge from relationships among neighboring regions.

\subsection{Limitations}

\rev{Our framework constructs flow patches from the flow field and encodes them to support semantic exploration of flow patterns. As a sampling-based approach, the coverage and spatial extent of flow patches depend on seed placement, seed spacing, and streamline tracing extent. For complex simulation data, subtle or spatially localized structures may remain difficult to capture when representative regions are insufficiently sampled. Our sensitivity analyses in Appendix~E examine how different seeding strategies and construction parameters influence structural coverage and retrieval performance. These results highlight the importance of appropriate sampling configurations, although they do not guarantee reliable coverage of all flow structures. Consequently, our framework remains most applicable when the relevant regional structures are adequately represented by the sampled patches.}

A second limitation concerns the scope of the learned flow representation. Our current framework primarily characterizes flow structures through streamline geometry and the spatial organization among neighboring patches. While this representation is effective for many geometry-dominated patterns, it may provide limited discrimination for structures that share similar shapes but differ in flow direction, temporal evolution, or underlying physical quantities. In addition, the current framework focuses on steady flow fields and does not explicitly model temporal relationships required for unsteady flow phenomena. Extending the representation with directional, physical, or temporal information would broaden the range of flow semantics.

\section{Conclusions and Future Work}

% In this work, we present a framework for regional and context-aware semantic representation of flow structures, enabling natural language-driven exploration of complex flow patterns. By constructing flow patches as intermediate representations and modeling their contextual relationships, our approach captures structural and contextual flow behaviors that cannot be represented by individual streamlines alone. Building upon these representations, we establish semantic alignment between flow patterns and textual descriptions, supporting both flow-to-text generation and text-to-flow retrieval. Case studies and quantitative analyses demonstrate that our method effectively captures meaningful flow structures and provides semantic correspondence between flow patterns and natural language.
% Our interactive interface demonstrates the power of natural language-driven exploration, enabling exploration of regional flow patterns.

In this work, we present a framework for regional and context-aware semantic representation of flow structures. By constructing flow patches and modeling their contextual relationships, our approach captures complex flow patterns beyond individual streamlines. We establish semantic alignment between flow representations and natural language, supporting both flow-to-text generation and text-to-flow retrieval. Case studies and quantitative analyses demonstrate the effectiveness of our approach, while the interactive interface illustrates its potential for natural language-driven exploration of complex flow fields.

In the future, we aim to further leverage large language models as powerful agents to enhance the intelligence and efficiency of natural language-based flow exploration. Beyond improving the interpretation of user intentions, such agents can actively guide the retrieval process by refining queries and coordinating different components within the framework. In particular, they can be integrated to dynamically adjust retrieval strategies and improve alignment quality. Therefore, the overall workflow can become more robust, accurate, and adaptive, ultimately improving user interaction and system usability.

\section*{Acknowledgements}
This research was supported in part by the Laoshan Laboratory (No. LSKJ202601900) and the National Natural Science Foundation of China through grants 62372484, 62672533, and 62172456.
The authors would like to thank the anonymous reviewers for their insightful comments.

\bibliographystyle{abbrv-doi-hyperref}
\bibliography{template}

\end{document}